\documentclass[letterpaper,twocolumn,10pt]{article}
\usepackage{iftex}
\ifXeTeX  %
  \expandafter\def\csname ver@microtype.sty\endcsname{2099/01/01}
  \expandafter\def\csname opt@microtype.sty\endcsname{kerning,spacing}
  \expandafter\def\csname ver@breakurl.sty\endcsname{2099/01/01}  %
  \AtBeginDocument{}
\fi
\usepackage[hidelinks]{hyperref}  %
\usepackage{usenix-2020-09}
\usepackage{amsmath,amssymb}
\usepackage{booktabs}
\usepackage{multirow}
\usepackage{enumitem}
\usepackage{array}
\usepackage{graphicx}
\usepackage{xcolor}
\usepackage{xspace}
\usepackage{subcaption}
\usepackage{tabularx}
\usepackage[normalem]{ulem}
\usepackage{titlesec}
\titlespacing*{\section}{0pt}{8pt plus 2pt minus 1pt}{4pt plus 1pt}
\titlespacing*{\subsection}{0pt}{6pt plus 2pt minus 1pt}{3pt plus 1pt}
\titlespacing*{\paragraph}{0pt}{3pt plus 1pt}{0.6em}
\ifdefined\RELEASE
  \newcommand{\dmi}[1]{}
  \newcommand{\dAI}[1]{}
  \newcommand{\cz}[1]{}
  \newcommand{\wy}[1]{}
  \newcommand{\TODO}[1]{}
\else
  \newcommand{\dmi}[1]{{\textcolor{blue}{[~D:~#1~]}}}
  \newcommand{\cz}[1]{{\textcolor[HTML]{800080}{[CZ: #1]}}}
  
  \newcommand{\dAI}[1]{{\color{orange}[d-ai: #1]}}
  \newcommand{\wy}[1]{{\textcolor{olive}{[~W:~#1~]}}}
  \newcommand{\TODO}[1]{{\textcolor{red}{TODO:~#1}}}
\fi

\newcommand{\sys}{Sandglass\xspace}

\definecolor{boxbg}{gray}{0.93}

\newcounter{observation}

\usepackage{placeins}
\AtBeginDocument{%
  \setlength{\abovedisplayskip}{4pt plus 1pt minus 1pt}%
  \setlength{\belowdisplayskip}{4pt plus 1pt minus 1pt}%
  \setlength{\abovedisplayshortskip}{2pt plus 1pt}%
  \setlength{\belowdisplayshortskip}{3pt plus 1pt minus 1pt}%
}
\begin{document}
\date{}
\title{Sandglass: One Narrow Waist, Many GPU Sharing Policies}
\author{
{\rm Chengzhi Lu}\thanks{Corresponding author: \texttt{chengzhi.lu@ntu.edu.sg}}\quad
{\rm Jiakang Cheng}\quad
{\rm Pang Wei Siong}\quad
{\rm Wenyan Chen}\quad
{\rm Dmitrii Ustiugov}\\
NTU Singapore
}
\maketitle
\suppressfloats[t]
\begin{abstract}
GPU sharing requires adapting resource allocations to changing demands and performance targets, even during kernel execution. Existing systems often couple sharing policies to execution mechanisms, limiting policy reuse and runtime adaptation. We present \sys{}, which decouples sharing policies from kernel execution through a \emph{resource window} serving as the narrow waist. It specifies a kernel's resource limits, when they change, and how quickly it should yield.
\sys{} enforces resource windows through execution-aligned signaling, cooperative resource reclamation, and elastic work readmission.
We implement \sys{} on NVIDIA GPUs and provide a preliminary port to AMD GPUs. \sys{} expresses four existing sharing policies in 14--32 lines each, enables cross-kernel policy reuse, and installs a new allocation table in a running SGLang service in under 60\,$\mu$s.
Under matched policies, \sys{} reduces foreground tail latency by up to 64\% at comparable background throughput. End-to-end evaluations demonstrate up to 75\% higher background throughput in inter-application sharing and a 14.4-percentage-point improvement in SLO attainment in intra-application sharing.
\end{abstract}

\section{Introduction}
\label{sec:intro}

GPU sharing allows multiple ML workloads to exploit otherwise idle compute capacity on the same GPU~\cite{xiang2025aegaeon,yu2026prism}. Production inference traces show that workload demands vary substantially across models and over time~\cite{xiang2026servegen,zheng2026model,dynamollm}. A sharing policy may grant a workload the entire GPU when others are idle, partition resources under sustained contention, or preempt running kernels to meet tight latency targets. As workload demands and performance targets change, deployments may need to switch sharing policies or adjust resource allocations even during kernel execution.

\begin{figure}[t]
\centering
\includegraphics[width=\columnwidth]{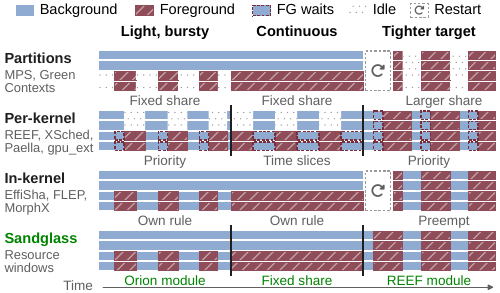}
\caption{GPU sharing under changing workload demands and latency targets (illustrative). \sys enforces different sharing policies through one narrow waist, enabling dynamic resource allocation and policy switching without restarting the deployment.}
\vspace{-1em}
\label{fig:policyswitch}
\end{figure}

Existing GPU sharing systems tie policies to the mechanisms that enforce them, making those policies difficult to reuse. MPS and Green Contexts provide active-thread limits and spatial partitioning, respectively~\cite{mps,greenctx}. Software schedulers control kernel dispatch and preemption~\cite{reef,paella}, while cooperative execution mechanisms support in-kernel yielding and resizing~\cite{effisha,flep,morphx}.
A sharing policy specifies how resources should be allocated as workload demands change, using the controls exposed by these mechanisms.
Programmable frameworks such as XSched and gpu\_ext support policy customization through their respective execution abstractions~\cite{xsched,gpuext}.
Changing sharing strategies can therefore require reconfiguring or replacing the execution mechanism. Fig.~\ref{fig:policyswitch} illustrates a deployment that transitions from bursty to sustained foreground demand
and then to a tighter latency target. In this example, the partition-based deployment restarts to enlarge the foreground partition, while the cooperative deployment restarts to adopt a preemptive policy.

Across phases shown in Fig.~\ref{fig:policyswitch}, the sharing policies impose different resource allocation requirements on the same background workload. Under opportunistic sharing, background kernels exploit idle capacity and release resources upon foreground demand. A fixed-share policy maintains a constant resource limit, while a preemptive policy requires background kernels to release resources promptly upon higher-priority demand. 
Each policy thus specifies which resources a kernel may occupy, when its allocation should change, and how quickly the change must take effect.  
We capture these allocation requirements in a \emph{resource window}, which forms a narrow waist between sharing policies and kernel execution mechanisms.

\begin{figure}[t]
\centering
\includegraphics[width=\columnwidth]{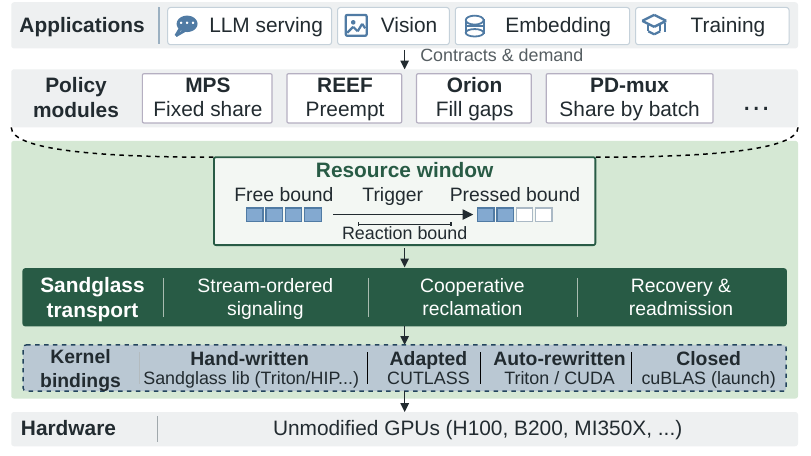}
\vspace{-1.5em}
\caption{Overview of \sys{}. Policy modules map application contracts and demand signals into the resource window, which a common transport enforces through diverse kernel bindings.}
\vspace{-.5em}
\label{fig:arch}
\end{figure}

We introduce \emph{\sys{}}, a common transport for enforcing resource windows across kernel implementations. Inspired by network transports, where different congestion-control algorithms share packet transmission and recovery mechanisms~\cite{jacobson,cubic}, \sys{} provides common execution mechanisms for diverse GPU sharing policies. %
As shown in Fig.~\ref{fig:arch}, applications specify performance requirements and publish runtime demand signals. Policy modules translate these inputs into resource windows that express temporal and spatial sharing with resource limits that can vary with demand, along with optional controls for memory-system interference. The common transport enforces these windows through a unified binding interface that exposes the execution capabilities of different kernels. \sys{} supports hand-written cooperative kernels, rewritten Triton and CUDA kernels, and adapted CUTLASS kernels, while controlling closed kernels at launch boundaries. This separation enables policy reuse across compatible kernel implementations and runtime policy switching without modifying the underlying execution mechanisms.

Building a common transport that enforces resource windows during kernel execution presents three challenges. First, \emph{execution-aligned coordination}. Host submissions may precede device execution, while CUDA and HIP graphs replay kernel sequences without individual host launches. \sys{} uses stream-ordered signaling to coordinate resource allocation changes with actual GPU execution across independently executing workloads. Second, \emph{safe resource reclamation}. GPU programming interfaces lack portable support for selectively suspending and resuming resident thread blocks. Moreover, reducing block occupancy may leave every SM occupied, preventing competing kernels with incompatible resource requirements from executing. \sys{} combines cooperative yielding with exclusive SM placement where supported and recovers unfinished work through recomputation or resumption. Third, \emph{reversible resource allocation}. Thread blocks that exit to release resources cannot rejoin their original launch, complicating capacity restoration when resource windows expand. \sys{} decouples work assignment from thread-block lifetimes and uses continuation launches to readmit unfinished work onto newly available SMs.

We implement \sys{} on NVIDIA H100 and B200 GPUs, with a preliminary port to AMD MI350X GPUs. Using resource windows, \sys{} expresses representative sharing policies from REEF~\cite{reef}, Orion~\cite{orion}, MorphX~\cite{morphx}, and LithOS~\cite{lithos} as reusable modules of 14--32 lines of code each. Under the same pause policy, \sys{} reduces foreground tail latency by 64\% relative to host gating at comparable background throughput. Compared with a dedicated gated kernel, the common transport incurs a 4--7\% reduction in background throughput when the foreground is idle. For inter-application sharing, \sys{} improves background throughput by up to 75\% over static GPU allocations when colocating inference with embedding or training, while keeping the foreground SLO miss rate below 1\%. For intra-application sharing, \sys{} dynamically switches between shared-SM execution and %
PD-Multiplexing's allocation policy~\cite{pdmuxpaper} in SGLang, improving SLO attainment by up to 14.4 percentage points over native PD-Multiplexing.
We make three contributions.
\begin{itemize}[leftmargin=*,nosep]
    \item We introduce the \emph{resource window}, a narrow waist that expresses GPU allocations and timing requirements independently of kernel execution mechanisms.
    \item We design \sys{}, a common GPU transport that enforces resource windows through stream-ordered signaling, cooperative resource reclamation, and elastic work readmission while preserving computational correctness.
    \item We implement and evaluate \sys{}, demonstrating policy expressiveness and cross-kernel reuse, runtime reconfiguration and switching among precompiled rules, and performance gains in inter- and intra-application sharing.
\end{itemize}

\section{GPU Sharing and Its Limitations}
\label{sec:background}

\subsection{GPU Execution and Sharing}
\label{sec:colocation}

GPUs schedule groups of cooperating threads onto hardware compute units. On NVIDIA GPUs, a thread block, also called a cooperative thread array (CTA), runs on a streaming multiprocessor (SM). 
On AMD Instinct GPUs, a work-group runs on a compute unit (CU). 
How many groups can reside on a unit depends on their register, on-chip memory, and thread requirements. Multiple kernels can execute concurrently when sufficient resources are available within a GPU context. 
GPU sharing exploits this capability to multiplex workloads with diverse resource demands and performance requirements, improving resource utilization and aggregate throughput.

Existing GPU sharing mechanisms can be broadly classified into hardware-supported and software-based mechanisms. Hardware-supported mechanisms provide resource control at different granularities. MPS active-thread limits constrain per-client resource usage, Green Contexts assign groups of SMs to streams, and Texture Processing Cluster (TPC) masks control kernel placement~\cite{mps,greenctx,libsmctrl,nvtaskset}, while MIG provides device-level partitioning and isolation~\cite{mig}. Software-based mechanisms coordinate kernel dispatch~\cite{abacus,orion,muxserve,bullet} or dynamically redistribute workloads across pre-created partitions~\cite{bless,pdmux,pdmuxpaper}. Kernel slicing creates smaller units for finer scheduling~\cite{tally,lithos}, while preemption and elastic kernels enable runtime resource reclamation~\cite{reef,xsched,morphx}.

\subsection{Limitations of Existing GPU Sharing Systems}
\label{sec:gaps}

Existing GPU sharing mechanisms support diverse sharing strategies through different control interfaces and execution capabilities. These differences introduce two limitations in developing and enforcing reusable sharing policies.

\noindent\textbf{L1. Mechanism-specific policy interfaces.} Existing GPU sharing systems express resource allocation decisions through different control operations. For example, %
PD-Multiplexing~\cite{pdmux,pdmuxpaper} adjusts compute allocation by selecting among pre-created spatial partitions, while MorphX changes the SM allocation of transformed kernels~\cite{morphx}. Programmable frameworks such as XSched, Paella, and gpu\_ext support policy customization through their execution abstractions~\cite{xsched,paella,gpuext}. This dependence on mechanism-specific controls limits policy reuse across systems and complicates runtime adaptation when new sharing policies require different execution capabilities. Switching sharing strategies may therefore require reconfiguring or replacing the execution mechanisms.

\noindent\textbf{L2. Limited support for dynamic resource enforcement.} Existing mechanisms differ in when and how they enforce allocations. Partitioning mechanisms and launch-level schedulers regulate allocations at configuration or dispatch boundaries~\cite{mig,mps,greenctx,orion,paella}, while preemption and cooperative execution provide finer-grained control over running kernels~\cite{reef,xsched,effisha,flep,morphx}. Enforcing dynamic resource allocations requires coordinating allocation changes with GPU execution, reclaiming usable resources while preserving unfinished work, and restoring execution capacity when allocations expand. Host submissions may precede device execution, and GPU graphs can replay kernel sequences without individual host launches. Resource reclamation also requires more than reducing CTA occupancy. In our experiment, a co-runner retaining one CTA on every SM increases the latency of a GEMM with an incompatible shared-memory carveout from 15\,$\mu$s to 2.7\,ms. Exited CTAs cannot rejoin their original launch, so allocation expansion alone cannot restore kernel parallelism.

These limitations motivate a narrow waist for GPU sharing that specifies resource allocation requirements independently of execution mechanisms, and a common transport that enforces these requirements across kernel implementations.

\section{The Resource Window as the Narrow Waist}
\label{sec:window}

GPU sharing policies differ in the resource limits they assign to kernels and how quickly those limits take effect. Allocation changes may take effect at kernel launch boundaries or require reclaiming resources from running kernels. We introduce the \emph{resource window}, which specifies a kernel's allocation bounds, the conditions that trigger allocation changes, and a target reaction time for resource reclamation.

\begin{figure}[t]
\centering
\includegraphics[width=\columnwidth]{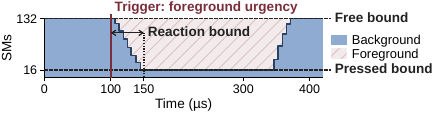}
\vspace{-1.8em}
\caption{Resource window of a background kernel. In this example, the policy asks the background kernel to meet the pressed bound within 50\,$\mu$s of trigger activation. Once the trigger clears, the free bound is restored.}
\label{fig:window}
\end{figure}

\vspace{-.3em}
\subsection{Resource Window Semantics}
\label{sec:res_win}

Consider a latency-sensitive inference service sharing an H100 NVL GPU with a background batch job (Fig.~\ref{fig:window}). While the inference service is idle, the \emph{free bound} allows the background kernel to use all 132 SMs. When the inference service has work, it publishes an urgency signal. Foreground urgency serves as the \emph{trigger} for switching to the \emph{pressed bound}, which limits the background kernel to 16 SMs. The \emph{reaction bound} specifies the target time for the background kernel to conform to the pressed bound, here 50\,$\mu$s from trigger activation. Once urgency clears, the free bound again lets the background kernel reclaim available SMs.

The allocation bounds in this example remain fixed across trigger transitions. More generally, both bounds can be updated during execution as workload demands and performance requirements change. Separating the trigger from the allocation bounds allows a kernel to respond to runtime events without recomputing the resource allocation at each transition. The reaction bound also accommodates different response-time requirements, ranging from fine-grained resource reclamation during kernel execution to an unbounded reaction bound that allows the current kernel launch to finish.

Each allocation bound specifies the hardware compute units on which a kernel's programs may reside and the maximum number of \emph{active} programs per unit. Programs on excluded units must release their resources, while those exceeding the active-program cap may remain resident without executing tiles. In the shared-memory example in \S\ref{sec:gaps}, lowering the active-program cap could leave a block resident on every SM. Excluding an SM requires all background blocks on it to exit.
With hardware support, the resource window can also mitigate memory interference by pacing requests or lowering cache retention priority for streaming traffic.

\begin{table}[t]
\centering
\footnotesize
\setlength{\tabcolsep}{3pt}
\caption{Resource-window representations of selected GPU sharing policies. All denotes the available SMs, and $K$ denotes a policy-determined resource limit. Reaction bound indicate time scales of existing implementations.}
\vspace{-1.2em}
\begin{tabularx}{\columnwidth}{@{}>{\raggedright\arraybackslash}X@{\hspace{4pt}}c@{\hspace{4pt}}c@{\hspace{5pt}}>{\raggedright\arraybackslash}p{0.2\columnwidth}@{\hspace{5pt}}>{\raggedright\arraybackslash}p{0.215\columnwidth}@{}}
\toprule
System & Free & Pressed & Trigger & Reaction bound \\
\midrule
MPS, Green Contexts~\cite{mps,greenctx}
& $K$ & $K$ & -- & -- \\
\addlinespace[2pt]
Time slicing, EffiSha~\cite{effisha}
& All & 0 & Quota expiry & ASAP \\
\addlinespace[2pt]
REEF, XSched, FLEP~\cite{reef,xsched,flep}
& All & 0 or $K$ & Higher priority & ASAP ($\mu$s--ms) \\
\addlinespace[2pt]
Orion~\cite{orion}
& All & 0 or $K$ & Foreground demand & Unbounded \\
\addlinespace[2pt]
PD-mux, Bless, MorphX, LithOS~\cite{pdmux,bless,morphx,lithos}
& All & $K$ & Competing demand & Policy-defined ($\mu$s--ms) \\
\bottomrule
\end{tabularx}
\label{tab:builds}
\end{table}
\subsection{The Transport Contract}
The transport is a common execution layer that enforces resource windows across kernel implementations, allowing sharing policies to remain independent of kernel-specific execution mechanisms. To accommodate differences in kernel capabilities, we define a transport contract that specifies the guarantees provided to sharing policies and the requirements on kernel bindings.

\emph{Capability-aware resource enforcement.} A sharing policy may specify the same resource window for kernels with different execution capabilities. Requiring all kernels to enforce the window at the same granularity would either restrict the applicability of the contract or prevent kernels from exploiting finer-grained control. We therefore allow kernels to declare their supported yield points and let the transport determine how to enforce resource windows based on kernel capabilities, policy requirements, and the deployment's overhead budget. If the reaction bound cannot be satisfied, the transport uses the finest control permitted by the overhead budget. Reaction bounds are thus best-effort targets whose attainment depends on kernel capabilities and runtime conditions. Policies can use capability information and runtime feedback to adjust their allocation decisions. The allocation bounds constrain the resources a kernel may occupy, with actual capacity determined by resource availability and hardware scheduling.

\emph{Policy-independent execution guarantees.} Enforcing a resource window may interrupt ongoing computation or temporarily prevent a kernel from making progress. Leaving work recovery to individual policies would couple their allocation decisions to kernel execution and recovery mechanisms. We therefore make computational correctness and execution continuity part of the transport contract. The transport preserves unfinished work across window transitions, ensures exactly-once result commitment for bindings that support safe work recovery, and readmits unfinished work as execution capacity becomes available. These guarantees also apply throughout GPU execution graph replay, allowing policies to change resource allocations without managing the recovery of interrupted computation. To preserve forward progress, the transport may permit limited execution after bounded waits expire under a zero window.

\emph{Common kernel binding.} To provide these guarantees across kernel implementations, the contract requires kernels to expose their execution capabilities through a common binding interface. Kernels that cooperate with the transport provide yield points during execution and support interruption and recovery at these points without losing work or duplicating visible side effects, while closed kernels permit resource control only at launch boundaries. Cooperative work units also tolerate the deferred admission of other work units. These requirements allow the transport to manage resource enforcement and work recovery independently of the sharing policy. Consequently, new kernels can reuse existing policies through compatible bindings, while new policies can operate over existing kernels through resource windows.

\emph{Scope of the contract.} We restrict the contract to resource usage controllable through kernel execution, including compute allocation and optional memory-traffic controls. Resource management operations beyond kernel execution, including device-wide clock scaling~\cite{lithos}, device memory allocation, hardware isolation~\cite{mig}, and application-level admission control~\cite{breakwater}, remain the responsibilities of their respective system layers. This restriction keeps the waist narrow while accommodating diverse sharing policies.

\begin{figure}[t]
    \centering
    \includegraphics[width=\columnwidth]{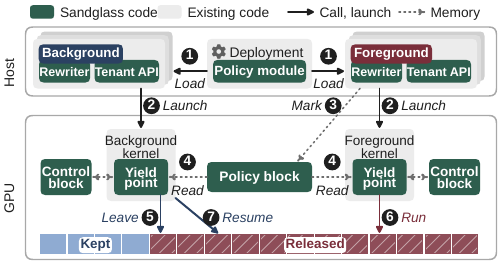}
    \vspace{-1em}
    \caption{Architecture and workflow of \sys{}. (1)~The deployment configures policy modules. (2)~Cooperative kernels launch with their control blocks. (3)~The foreground publishes its urgency in stream order. (4)~Cooperative programs evaluate their resource windows. (5)~Background programs outside the window yield and return unfinished work when necessary. (6)~The hardware dispatches foreground programs onto the released SMs. (7)~When foreground demand subsides, the background kernel readmits unfinished work and regains available capacity. An unmodified foreground kernel only needs to publish its urgency.}
    \label{fig:workflow}
\end{figure}

\subsection{Policy Expressiveness}
\label{sec:window-existing}
\label{sec:window-limits}
Table~\ref{tab:builds} shows how resource windows capture allocation decisions in representative GPU sharing policies. Fixed sharing uses identical free and pressed bounds, while time slicing and priority-based sharing activate tighter bounds upon quota expiration or higher-priority demand. Demand-driven spatial sharing adjusts allocation bounds according to competing workloads. The reaction bound accommodates responses ranging from immediate resource reclamation to letting running kernels finish. Together, these fields provide a common representation of diverse sharing policies.

While these policies share a common representation, they differ in how they determine resource windows. A policy combines tenant contracts, including priority, weight, maximum slowdown, and minimum throughput relative to solo execution, with runtime measurements and signals such as activity, urgency, deadlines, and remaining work. Policies may also use strategy-specific information, such as Orion's kernel profiles, MorphX's compute intensities, and PD-Multiplexing's allocation table. The deployment sets admissible contracts and limits on priorities and weights.

The resource window thus forms the narrow waist between sharing policies and kernel execution. By expressing policy decisions as resource windows, the transport can enforce different policies through common execution mechanisms. Compatible kernels can reuse policies through their transport bindings, while deployments can update policy parameters or switch policies within the same precompiled dispatcher at runtime without changing the transport or kernels.

\section{The \sys{} Transport}
\label{sec:design}
\label{sec:window-mechanisms}

We use \sys{}'s common transport to enforce resource windows by coordinating allocation changes directly on the GPU execution path. We describe its NVIDIA implementation, using the resource window in Fig.~\ref{fig:window} as a running example to illustrate the workflow in Fig.~\ref{fig:workflow}. When the foreground publishes urgency in stream order, the background kernel observes the trigger and activates its pressed bound (\S\ref{sec:design-signals}). To contract the window from 132 to 16 SMs, the 50\,$\mu$s reaction bound guides yield-point selection: cooperative programs on excluded SMs yield and return unfinished work when necessary, releasing these SMs for foreground execution (\S\ref{sec:design-tiles}). When urgency clears, the window reopens, and the transport readmits unfinished work to restore the background kernel's execution capacity (\S\ref{sec:design-admission}). Table~\ref{tab:api} summarizes the interfaces through which tenants publish demand, policies specify resource windows, and cooperative kernels enforce them. \S\ref{sec:design-portability} discusses the portability of \sys{} to other GPU architectures.

\begin{table}[t]
    \centering
    \footnotesize
    \setlength{\tabcolsep}{3pt}
    \caption{Transport interfaces for resource window specification and enforcement. $^\dagger$Optional.}
    \vspace{-1em}
\begin{tabularx}{\columnwidth}{@{}l@{\hspace{6pt}}l@{\hspace{6pt}}>{\raggedright\arraybackslash}X@{}}
        \toprule
        Interface & Operation & Responsibility \\
        \midrule
        Tenant API
            & \texttt{join}
            & Register a tenant contract \\
            & \texttt{mark}, \texttt{set}
            & Publish runtime signals \\
        \addlinespace[2pt]
        Policy hooks
            & \texttt{window}
            & Specify resource windows \\
            & \texttt{on\_sample}, \texttt{on\_event}
            & Receive runtime feedback \\
            & \texttt{memory}, \texttt{pace}$^\dagger$
            & Regulate memory traffic \\
            & \texttt{rank}$^\dagger$ & Specify SM placement order \\
        \addlinespace[2pt]
        Kernel binding
            & \texttt{begin}, \texttt{claim}
            & Admit programs and assign tiles \\
            & \texttt{advance}, \texttt{end}
            & Enforce windows, end launches \\
        \addlinespace[2pt]
        Deployment
            & \texttt{write\_param}
            & Update policies at runtime \\
        \bottomrule
    \end{tabularx}
    \label{tab:api}
    \vspace{-1em}
\end{table}

\begin{figure}[t]
    \centering
    \includegraphics[width=\columnwidth]{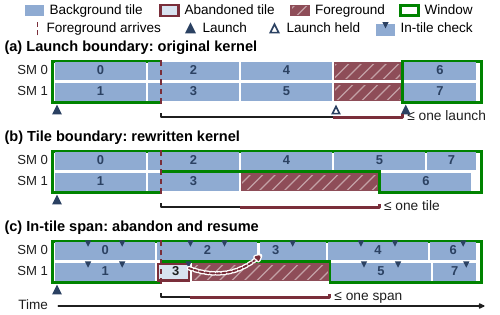}
\vspace{-2em}
    \caption{Resource reclamation at different yield points. Brackets show foreground waiting and execution.}
    \label{fig:yieldpoints}
    \vspace{-.5em}
\end{figure}
\subsection{Execution-Aligned Signaling}
\label{sec:design-signals}

\emph{Asynchronous GPU execution complicates timely demand signaling.} Host-side submissions may precede device execution, while CUDA graphs can replay sequences of kernels without individual host launches. Moreover, if publishing a demand signal requires an available SM, the signal itself may be delayed by the kernels that need to release resources. Enforcing resource windows therefore requires a mechanism for independently executing tenants to exchange demand signals in GPU execution order.

\sys{} uses a shared device-memory \emph{policy block} to convey tenant requirements and runtime demand to independently executing kernels. For each tenant, the policy block stores a contract specifying its priority, weight, and performance requirements, along with runtime signals such as activity (queued work), urgency (demand for resource reclamation), deadlines, and remaining work. Tenants register contracts with \texttt{join} and update signals with \texttt{mark} and \texttt{set} (Table~\ref{tab:api}). To align urgency updates with GPU execution, \sys{} uses stream-ordered memory operations that execute independently of SM availability, allowing foreground tenants to signal demand even when competing kernels occupy the GPU. Per-step signaling avoids premature resource reclamation caused by early host submissions and supports CUDA graph replay, while marking a busy period amortizes signaling across steps. Tenants renew urgency leases while demand persists. If renewals stop, leases expire and stale urgency no longer restricts competing kernels.

While the shared policy block exposes tenant requirements and runtime demand, each cooperative kernel maintains a \emph{control block} specifying its active policy module and associated parameters. 
At tile boundaries, cooperative programs read both blocks and invoke the policy's \texttt{window} hook to compute their resource windows. When in-tile checks are enabled, programs also poll the urgency signal at span boundaries and can yield before the tile finishes.
Policies can further adapt using runtime feedback (\texttt{on\_sample}, \texttt{on\_event}) and optionally control traffic (\texttt{memory}, \texttt{pace}). The deployment can update policy parameters (\texttt{write\_param}) or switch among compatible modules through the control block, allowing running kernels to adopt new allocation rules at tile boundaries without restarting applications or recapturing CUDA graphs. The transport enforces the resulting resource windows through cooperative resource reclamation and elastic work readmission.

\subsection{Cooperative Resource Reclamation}
\label{sec:design-tiles}
\emph{Limited control over running kernels complicates safe resource reclamation.} GPU programming interfaces lack a portable mechanism for interrupting running programs and recovering unfinished computation. The reaction bound of a resource window guides the choice of control granularity for resource reclamation. As shown in Fig.~\ref{fig:yieldpoints}(a), launch-boundary control allows running kernels to finish and gates subsequent launches. Tile-boundary control allows cooperative programs to release resources after completing their current tiles (Fig.~\ref{fig:yieldpoints}(b)). Shorter reaction bounds may require programs to yield within tiles (Fig.~\ref{fig:yieldpoints}(c)). Finer-grained control reduces reclamation latency but may incur additional execution and recovery costs. To limit these costs, \sys{} selects the coarsest control granularity expected to satisfy the reaction bound, subject to kernel capabilities and the deployment's overhead budget. In-tile checks are enabled only when tile-boundary yielding is insufficient. If no admissible configuration is expected to meet the bound, \sys{} falls back to the finest available control.

\noindent\textbf{Recoverable tiles.} In-tile yielding interrupts computation before a tile completes. To preserve computational correctness, \sys{} uses tiles as independently recoverable units of work. Cooperative kernels divide long reductions into spans and check the resource window at span boundaries. Departing programs return unfinished tiles to the transport for subsequent execution. Following REEF~\cite{reef}, a tile can be abandoned and recomputed in the same arithmetic order if it reads immutable inputs and has not performed a visible store. Kernels supporting resumption preserve execution progress or intermediate states to avoid repeating completed computation or duplicating visible stores. This limits recovery costs to interrupted tiles while allowing programs in the window to keep running.

\noindent\textbf{SM placement and residency.}
\label{sec:design-windows}
Recoverable tiles allow programs to exit safely, but reducing program occupancy alone may leave every SM occupied. Incompatible resource requirements can then prevent competing kernels from using the released capacity. \sys{} supports exclusive SM placement by reserving hardware resources on retained SMs. When the window contracts in our example from Fig.~\ref{fig:window}, programs on the 116 excluded SMs exit entirely, making these SMs available for hardware dispatch. The transport also enforces the active-program cap on the 16 retained SMs. Excess programs may remain resident without executing tiles and resume when the cap increases. Cooperative kernels can also pace memory traffic and use cache marking.

\subsection{Elastic Work Readmission}
\label{sec:design-admission}

\emph{GPU launch semantics complicate reversible resource allocation.} Programs that release resources by exiting cannot rejoin their original kernel launch. Furthermore, simply adding window checks to conventional kernel launches allows queued programs to occupy released SMs and immediately exit under a contracted window. This may exhaust pending programs before the window reopens, leaving the kernel unable to exploit newly available capacity.

To preserve unfinished work independently of the programs that execute it, \sys{} decouples tile assignment from program lifetimes through persistent execution~\cite{effisha,flep,morphx}. Each launch contains only as many programs as can reside concurrently. Once admitted under the current window, programs claim tiles from shared execution state. Yielding programs return interrupted tiles and any unstarted tiles they reserved, so other admitted programs can take over.

Returning tiles preserves unfinished work, but programs that have exited cannot use newly available SMs. A continuation launch of the same logical job restores that parallelism. To allow newly launched programs to occupy SMs made available by window expansion, long-running jobs periodically stop claiming tiles and let the current launch complete. Subsequent launches admit programs under the current resource window and process the remaining tiles.

Since the number of continuation launches depends on window transitions at runtime, provisioning a fixed launch sequence may introduce redundant launches or leave work unfinished. \sys{} therefore captures continuations within a device-controlled conditional loop in CUDA graphs. The controller determines whether further launches are needed based on job progress and resource availability. When the window closes completely, device-side gates defer subsequent launches for a bounded period. To prevent indefinite stalls, the controller transfers unfinished work to a draining launch if regular continuations stop making progress, allowing one program to complete the remaining work even if the window remains closed. Upon job completion, the transport resets its execution state for subsequent replays. This enables elastic resource allocation during CUDA graph replay without graph recapture or host coordination for individual continuations.

\section{Implementation and Integration}
\label{sec:impl}

We implement \sys{} on NVIDIA GPUs, with a preliminary port to AMD MI350X GPUs. The core runtime comprises approximately 4.7K lines of code (LOC), including the device transport, host runtime, and tenant API. Our cooperative kernel library is primarily implemented in Triton and Gluon, with additional bindings for CUTLASS and transformed CUDA kernels. We also implement an automatic Triton rewriter and 27 sharing policy modules. 
We developed \sys{} with AI coding agents, which implemented code and ran experiments under our design and manually reviewed the critical code.
\subsection{Common Transport Implementation}

\noindent\textbf{Policy execution.}
Policy modules subclass \texttt{Policy}, defining device-side hooks and execution requirements (Fig.~\ref{fig:hpf}). The tenant API shares the policy block across processes through CUDA IPC and publishes urgency using \texttt{cuStreamWriteValue32} on execution streams or a high-priority side stream for busy periods. Programs evaluate the \texttt{window} hook at tile boundaries through \texttt{begin} and \texttt{advance}, while in-tile checks poll the monitored urgency word. Modules declaring \texttt{LEADER} delegate policy evaluation to the anchor program and program~0, allowing other programs to read their published decisions.
Triton and Gluon specialize kernels with policy modules as compile-time arguments, while CUTLASS and transformed CUDA kernels link modules as PTX libraries. Parameter updates and switches among precompiled modules require no recompilation.

\begin{figure}[t]
{\footnotesize
\begin{verbatim}
class HPF(Policy):
    params = names("keep", "cap", "watch", "idle")

    @triton.jit
    def window(PB, CTRL, ME):
        hp = param(CTRL, "watch")
        pending = word(PB, hp) != 0
        return (pending,             # trigger
                param(CTRL, "keep"), # pressed SMs (0)
                param(CTRL, "cap"),  # programs per SM
                param(CTRL, "idle"), # free SMs (0 = all)
                hp, SOON)            # watched, reaction bound

    # Optional hooks (unused by HPF)
    def pace(...):   pass
    def memory(...): pass
    def rank(...):   pass
\end{verbatim}}
\vspace{-1.5em}
\caption{An HPF policy module simplified from the prototype, with unused optional hooks shown as stubs. 
}
\label{fig:hpf}
\end{figure}

\noindent\textbf{Execution state and recovery.}
Cooperative kernels supply tile bodies to a shared driver or a scheduler warp in Gluon. Admitted programs acquire tiles through atomic claims or compare-and-swap operations on the returned-work queue. Each queue entry stores the tile index and recovery metadata, such as reduction positions and accumulator workspace slots for GEMMs. An anchor program remains on the lowest-ranked admitted SM while the window permits execution. Departing programs publish returned work before decrementing the residency counter with release semantics, which the last resident program reads with acquire semantics before processing outstanding work.

\noindent\textbf{Continuation launches.}
Long-running kernels stop claiming tiles after a 500\,$\mu$s execution budget. For zero windows, a single-program gate polls the \texttt{window} hook until the window opens, the job completes, or a 20\,ms timeout expires. During CUDA graph replay, a single-thread controller drives a conditional WHILE node using completed-tile counts. Regular continuations terminate upon job completion, repeated rounds without progress, or reaching a round limit. If work remains, a draining launch retains its anchor even under a zero window to complete the job. Eager execution schedules a fixed number of continuations based on recent execution times, plus one slack launch. Execution state is reset upon completion for subsequent graph replays.

\noindent\textbf{Resource enforcement and overhead.}
\sys{} enforces exclusive SM placement by reserving dynamic shared memory for compute-bound kernels and thread slots or registers for memory-bound kernels to preserve L1 capacity. Relaxed per-SM atomic counters enforce active-program caps, with excess programs waiting for active slots without releasing residency. The \texttt{pace} and \texttt{memory} hooks regulate inter-segment delays and cache hints. When no other tenant is active or pending, kernels execute their original tile bodies through a static persistent fast path.

\subsection{Kernel Integration}
\label{sec:design-transparent}

\noindent\textbf{Kernel bindings.}
Our cooperative kernel library implements GEMM, streaming, and convolution kernels through the common transport ABI. In our split-K implementation, the last arriving unit completes the reduction, eliminating waits for unadmitted units. We manually replace CUTLASS's tile scheduler with the transport's claim loop and adapt an LLVM pass from MorphX~\cite{morphx} to automatically transform CUDA kernels into cooperative loops. Both integrations use a generated C header defining the transport ABI. For Triton~\cite{triton} kernels, a 3.6K-LOC rewriter intercepts \texttt{JITFunction.run} and transforms one-program-per-tile kernels into persistent loops, preserving their tile bodies, compilation options, and autotuned configurations. The rewriter benchmarks original kernels during autotuning, while graph capture and replay hooks publish urgency around graph execution. Kernels with unsupported synchronization, control flow, or incompatible ABI versions retain their original execution paths. Closed kernels support only launch-boundary control.

\noindent\textbf{Control granularity.}
For each kernel configuration and grid, \texttt{sandglass.auto} measures cooperative execution overhead outside CUDA graph capture and selects the finest supported control level within the overhead budget (10\% by default). A supported policy-declared minimum level takes precedence over the budget. Short or expensive-to-transform kernels may retain launch-boundary control. For kernels supporting in-tile yielding, the transport estimates reaction latency from measured tile durations and a fixed cost of approximately 6\,$\mu$s. It enables in-tile checks only when tile-boundary yielding is insufficient, using the longest configurable interval expected to satisfy the reaction bound. Streaming kernels check every two segments. If no supported yield point is expected to meet the bound, the transport uses the finest available one and records a predicted violation in debug builds.

\subsection{Deployment and Portability}

\noindent\textbf{Application integration.}
Co-located tenants run within one process or as clients of the same MPS daemon. Protected jobs retain their native kernels and publish demand in stream order. For unmodified applications, \sys{} treats CUDA streams as tenants and derives urgency from stream priorities within deployment limits. Within a shared process, tenants synchronize only their own streams to avoid waiting for other tenants' gated launches. Resource windows operate within the available GPU partition, with context scheduling and fault isolation remaining under hardware control. A fatal fault in one MPS client may affect other clients.

\noindent\textbf{Serving-framework integration.}
We integrate \sys{} into SGLang by separating PD-Multiplexing's allocation policy from its execution mechanisms. Decode publishes its batch size in stream order and retains its native kernels, while prefill uses cooperative GEMMs for its linear layers. Both stages share an attention backend and a CUDA graph set across two streams. The integration replaces 138 lines of sharing mechanisms with 39 lines of transport call sites, leaving the 203 lines of split-prefill scheduling unchanged. Slowdown signals and phase updates bring the evaluated deployment to 66 call-site lines (\S\ref{sec:case-pd}). Cooperative GEMM integration and prefill graph replay require another 90 and 247 lines, respectively. We load the integration via import hooks, leaving the installed SGLang package intact.

\noindent\textbf{Hardware portability.}
\label{sec:design-portability}
On NVIDIA B200 GPUs, \sys{} retains the same transport and policy modules, adapting the kernel library with architecture-specific tile configurations and a \texttt{tcgen05} GEMM backend in Gluon. 

The preliminary MI350X port reuses \sys{}'s policy-block layout, leases, and continuation protocol, with work claiming and admission implemented in HIP C++. It supports three policy modules and cooperative GEMM and streaming kernels with tile-boundary yielding, while in-tile yielding and automatic rewriting remain unsupported. HIP graph urgency signaling uses atomic kernels that may wait for available CUs, and shared-memory reservation for exclusive placement is disabled. We compare the port with native AMD mechanisms under matched GEMM and streaming policies in \S\ref{sec:eval-overhead}.

\section{Evaluation}
\label{sec:eval}
\label{sec:cases}
\providecommand{\pend}{\textcolor{gray}{pending}}

Our evaluation examines policy expressiveness and cross-kernel reuse, application-level sharing and runtime adaptation, transport effectiveness, and overhead and portability.

\subsection{Methodology}
\label{sec:eval-method}

\noindent\textbf{Testbed.}
We conduct our main experiments on four NVIDIA H100 NVL GPUs with CUDA 13, PyTorch 2.13, and Triton 3.7.1, and repeat controlled experiments on B200 GPUs with Triton 3.9 and, with the HIP prototype, on an AMD MI350X GPU with ROCm 10.2. Co-located applications run as separate processes under a private MPS daemon at default GPU clocks. Repetitions are interleaved after a cool-down.

\noindent\textbf{Workloads.}
Following MorphX~\cite{morphx}, we evaluate inter- and intra-application GPU sharing. For inter-application sharing, we co-locate ResNet-50 inference (32-image requests, dynamic batches of up to 64) with BGE-large embedding (about 16K tokens per batch) or ViT-B/16 training (batch 64). 
For intra-application sharing, we multiplex prefill and decode in SGLang serving Qwen3-8B, with and without a separate embedding job. Serving workloads use arrivals derived from the Azure LLM Inference Trace 2024~\cite{dynamollm} and synthetic bursts. We also test GEMM, convolution, and streaming kernels under varied demand in controlled experiments.

\noindent\textbf{Baselines.}
We compare \sys{} with MPS, Green Contexts, hardware time slicing, CUDA stream priorities, XSched~\cite{xsched}, TGS~\cite{tgs}, PD-Multiplexing~\cite{pdmux}, and MorphX~\cite{morphx}, which we port to H100. We sweep allocations for MPS and Green Contexts and implement matched policies as \sys{} modules. For prefill--decode, we reuse PD-Multiplexing's original batch-size-dependent SM allocation table. We also implement Orion~\cite{orion} and REEF~\cite{reef} allocation policies as modules. 

\begin{table}[t]
\centering
\footnotesize
\setlength{\tabcolsep}{4pt}
\caption{Implementation of representative sharing policies. Module LOC excludes host-side feedback loops.}
\label{tab:modules}
\begin{tabular}{@{}lrl@{}}
\toprule
Policy & Module LOC & Hooks \\
\midrule
REEF & 18 & window \\
Orion & 20 & window \\
MorphX & 32 & window \\
LithOS & 14 & window \\
PD-Multiplexing & 25 & window, rank \\
\midrule
HPF & 11 & window \\
Fixed share & 39 & window, pace, memory \\
SLO-aware sharing (SloShare) & 46 & window, pace, memory \\
\bottomrule
\end{tabular}
\end{table}
\noindent\textbf{Metrics.}
For ResNet-50 inference, we compare background throughput under a latency SLO of 1.5$\times$ solo p99 and a 1\% request-miss budget.
For LLM serving, a request meets its SLO if its time to first token (TTFT) meets DynamoLLM's target for its input length~\cite{dynamollm} and its p99 time between tokens (TBT) targets to 50\,ms. For concurrent training, we report normalized throughput under a throughput floor for the priority job. Controlled experiments measure foreground p99 latency and background throughput relative to solo execution.

\subsection{Policy Expressiveness and Reuse}
\label{sec:eval-faithful}
\label{sec:eval-express}

\noindent\textbf{Expressing sharing policies.} Table~\ref{tab:modules} shows how representative GPU sharing policies use the resource window interface. The allocation rules of REEF, Orion, MorphX, and LithOS require only 14--32 lines of policy code and use the same \texttt{window} hook, despite differences in their original execution mechanisms. The narrow waist suffices to express these allocation rules. PD-Multiplexing expresses its batch-dependent SM allocation and placement rules in 25 lines of policy code. Additional hooks support memory-traffic control and SM placement. All policy modules share the transport mechanisms for resource reclamation and work recovery. The LithOS module covers its per-kernel allocation rule (\S\ref{sec:window-limits}).

The common interface also enables code reuse when developing policies. For example, SloShare extends the fixed-share module with seven lines of module code, allowing a host-side feedback loop to adjust the pressed bound based on request latency. Both modules use the same enforcement mechanisms.

\begin{figure}[t]
\centering
\includegraphics[width=\columnwidth]{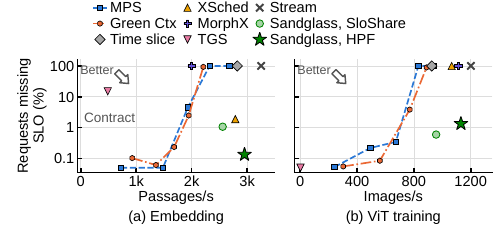}
{\phantomsubcaption\label{fig:e2e}}
{\phantomsubcaption\label{fig:vittrain}}
\vspace{-2em}
\caption{ResNet-50 inference co-located with (a)~BGE-large embedding and (b)~ViT-B/16 training. The dashed line marks the 1\% SLO miss budget.}
\vspace{-.5em}
\label{fig:e2e-vittrain}
\end{figure}

\phantomsection
\label{sec:eval-reuse}
\label{sec:eval-frontends}
\noindent\textbf{Cross-kernel reuse.}
To evaluate policy reuse across kernel implementations, we apply demand-gated and static-share policies to GEMM, streaming, and automatically rewritten vLLM attention kernels. All six combinations enforce their allocation rules and produce bit-identical outputs, requiring only policy parameter configuration without code modifications. Without resource control, these kernels slow bursty foreground decode by 9--37$\times$. Restricting background execution to eight SMs during foreground activity keeps foreground p99 within 1.4--1.6$\times$ of solo, while reopening the window during idle periods retains 33--81\% of background throughput. GEMM and streaming kernels yield within tiles, while attention yields at tile boundaries. 

\subsection{End-to-End Performance}
\label{sec:eval-e2e}
\label{sec:eval-decouple}

\begin{figure}[t]
\centering
\includegraphics[width=\columnwidth]{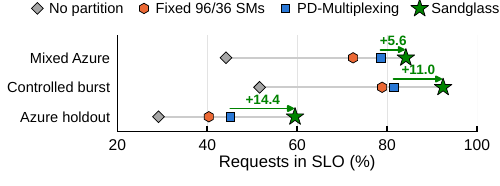}
\vspace{-2em}
\caption{SLO attainment of Qwen3-8B serving with prefill--decode multiplexing. Arrows indicate gains over the strongest baseline in percentage points.}
\vspace{-.5em}
\label{fig:pdlive}
\end{figure}
\noindent\textbf{Inter-application sharing.}
We co-locate ResNet-50 inference with embedding and training workloads (Fig.~\ref{fig:e2e-vittrain}). With BGE-large embedding, \sys{} under HPF achieves 2,953 passages/s with 0.13\% SLO misses, 75\% higher throughput than a 32-SM Green Context. Under the same priority policy, XSched achieves 2,787 passages/s but exceeds the 1\% miss budget (1.88\%). Static partitioning restricts embedding during inference idle periods, while XSched's host-side gating cannot defer dispatched work. \sys{} gates embedding projections in stream order, aligning resource restrictions with foreground execution. MorphX confines only embedding GEMMs to 93 of 132 SMs, leaving other embedding kernels unrestricted and inference without exclusive SMs. The resulting interference causes nearly all inference requests to miss their SLO.

With training, \sys{} under HPF reduces SLO misses from 99.4\% on XSched to 1.34\%, while increasing training throughput from 1,066 to 1,131 images/s. As closed kernels account for approximately half of training GPU time, reactive reclamation alone cannot meet the miss budget. SloShare adjusts allocations using request-latency feedback and gates subsequent closed-kernel launches, achieving 957 images/s with 0.59\% SLO misses, 42\% above the best feasible static allocation in throughput. These results highlight the benefits of execution-aligned enforcement and policy adaptation.

\phantomsection
\label{sec:eval-intra}
\label{sec:case-pd}
\label{sec:case-applimited}
\label{sec:case-overload}
\noindent\textbf{Intra-application sharing.}
We evaluate prefill--decode multiplexing in SGLang (Fig.~\ref{fig:pdlive}). \sys{} achieves SLO attainment of 84.2\% on the mixed Azure trace, 92.5\% on the controlled burst, and 59.5\% on the Azure holdout, outperforming native PD-Multiplexing by 5.6--14.4 percentage points. Native PD-Multiplexing retains its allocation between synchronized execution boundaries, even when decode has sufficient latency slack. By switching between shared-SM execution and PD-Multiplexing's allocation rule based on decode's remaining latency budget, \sys{} lets prefill use more compute in each batch while protecting decode latency.

\begin{figure}[t]
\centering
\includegraphics[width=\columnwidth]{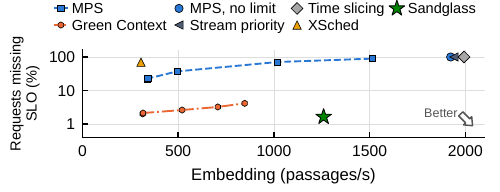}
\vspace{-2em}
\caption{Qwen3-8B prefill--decode multiplexing alongside BGE-large embedding on the Azure morning ramp. Lines sweep static MPS and Green Context allocations.}
\vspace{-.5em}
\label{fig:threetenant}
\end{figure}

\noindent\textbf{Multi-tenant sharing.}
We extend prefill--decode multiplexing with a separate BGE-large embedding job to test if the existing policies can support it (Fig.~\ref{fig:threetenant}). The PD-Multiplexing module still governs prefill and decode. A second policy shrinks the embedding window to eight SMs under prefill pressure. \sys{} achieves 98.3\% SLO attainment at 1,260 passages/s, delivering 4.0$\times$ the embedding throughput of a 4-SM Green Context at comparable attainment (98.0\%). Static allocations must always limit embedding to protect LLM serving, and MPS reaches at most 78.8\% attainment. With \sys{}, embedding expands its window as prefill demand subsides, independently of the prefill--decode allocation rule.

\begin{figure}[t]
\centering
\includegraphics[width=\columnwidth]{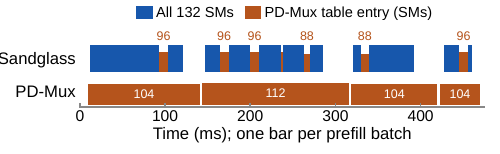}
\vspace{-2em}
\caption{Prefill SM allocations across four consecutive batches. Blue and orange denote full-GPU and PD-Multiplexing table-based allocations, respectively.}
\vspace{-.5em}
\label{fig:pdswitch}
\end{figure}
\subsection{Runtime Policy Adaptation}
\label{sec:eval-switch}

\noindent\textbf{Switching policies during execution.}
To understand the SGLang result in Fig.~\ref{fig:pdlive}, we trace how prefill allocations change within individual batches (Fig.~\ref{fig:pdswitch}). Across four consecutive prefill batches, \sys{} switches from full-GPU execution to table-based allocations seven times, reducing batch completion times by 16--28\% compared with PD-Multiplexing. Both allocation rules are compiled into the same dispatcher and switch without recompilation. PD-Multiplexing retains its allocation throughout each batch, while \sys{} adjusts prefill's allocation according to decode's remaining latency budget. A separate controlled experiment holds the allocation rule fixed and varies how often it receives an updated decode batch size. During a 16k-token prefill, per-step decode signals expand GEMM allocations from 88 to 112 SMs as decode requests complete, reducing prefill time by 7\% over latched signaling while keeping p99 TBT within the 68\,ms target. These results demonstrate that fine-grained policy adaptation enables prefill to exploit available compute capacity within individual batches.

\begin{figure}[t]
\centering
\includegraphics[width=\columnwidth]{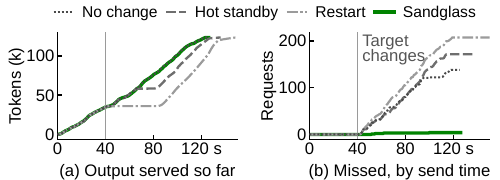}
\vspace{-2em}
\caption{Live reconfiguration of SGLang's SM allocation table at 40\,s. (a)~Cumulative output tokens. (b)~SLO misses by request submission time.}
\label{fig:switchtimeline}
\end{figure}

\noindent\textbf{Live policy reconfiguration.}
We evaluate the cost of adapting a running service to changing performance objectives. At 40\,s, we change SGLang's serving target from TTFT to inter-token latency, requiring a different SM allocation table (Fig.~\ref{fig:switchtimeline}). \sys{} installs the new table in under 60\,$\mu$s, with only 1--4 of the subsequent 211 requests missing the new target, compared with 138 when retaining the original table. Restarting the native server delays its first token by 43\,s. Hot-standby deployments miss 171 requests following a server failure and 100 requests in a separate run without failure. By decoupling policy parameters from application execution state, \sys{} accommodates changing performance objectives while preserving the model, KV cache, and captured graphs.

\noindent\textbf{Adapting to tenant dynamics.}
We examine how \sys{} redistributes resources as tenants join and leave. With eight weighted tenants, both \sys{} and MPS achieve throughput allocations within 1\% of the specified shares, with \sys{} incurring approximately 10\% lower aggregate throughput. Following changes in tenant membership, \sys{} readjusts resource shares within one 100\,ms interval. The remaining tenants retain approximately 90\% of their solo throughput, compared with 69\% under fixed MPS shares.

\subsection{Effectiveness of the Common Transport}
\label{sec:eval-mechanisms}

\phantomsection
\label{sec:eval-pairs}
\label{sec:case-mux}

\begin{figure}[t]
\centering
\includegraphics[width=\columnwidth]{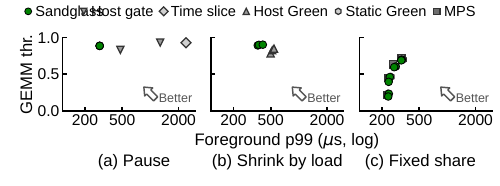}
\vspace{-2.5em}
\caption{Foreground p99 and background throughput under matched policies. Green circles represent \sys{} modules at the corresponding native allocation settings.}
\label{fig:pairs}
\vspace{-.5em}
\end{figure}

\noindent\textbf{Matched-policy performance.}
To isolate the effect of enforcement, we fix the allocation rule and vary the mechanism that applies it. We compare \sys{} with native mechanisms under pausing, demand-dependent shrinking, and fixed sharing (Fig.~\ref{fig:pairs}). Under pausing, \sys{} reduces foreground p99 by 64\% relative to host gating at comparable GEMM throughput. Under shrinking, it achieves 1.86$\times$ streaming throughput with 19\% higher foreground p99. Fixed sharing yields comparable latency and throughput. Dynamic allocation benefits most because host gating waits for dispatched work to finish and Green Context switching leaves background kernels idle.

To verify this attribution, we emulate native execution restrictions within \sys{}. Launch-boundary emulation brings foreground p99 within 10\% of native results in nine of ten settings and background throughput within 0.91--1.08$\times$ of native. Time-slicing emulation explains 69\% and 83\% of the latency gap for GEMM and streaming, respectively. With MorphX's allocation rule and identical transformed LLM kernels, \sys{} reduces foreground p99 from 41.3 to 34.3\,ms while increasing normalized background throughput from 0.63 to 0.70. With matched embedding kernels, the Green Context module achieves 4--12\% higher throughput than the native 40-SM configuration.

\begin{figure}[t]
\centering
\includegraphics[width=\columnwidth]{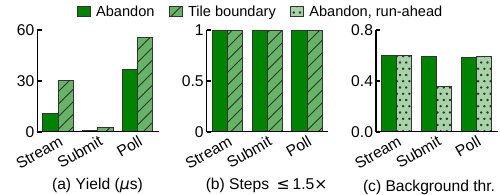}
\vspace{-2em}
\caption{Comparison of signaling mechanisms under the same resource window. In (c), foreground steps are submitted 1.2\,ms before execution. 
\vspace{-.5em}
}
\label{fig:central}
\end{figure}
\label{sec:eval-central}
\noindent\textbf{Execution-aligned signaling.}
We isolate the impact of signaling by applying the same strict-priority 16-SM window to a GEMM with different demand notification mechanisms (Fig.~\ref{fig:central}). A polling interposer releases SMs 26\,$\mu$s later than \sys{}. Submission-based signaling achieves comparable foreground latency but restricts background execution prematurely. When foreground steps are submitted 1.2\,ms before execution, \sys{} retains 60--65\% of solo background throughput, compared with 35--36\% under submission-based signaling. All configurations keep at least 99.9\% of foreground steps within 1.5$\times$ solo p99. By aligning resource contraction with foreground execution, stream-ordered signaling improves background throughput while protecting foreground latency.

\begin{figure}[t]
\centering
\includegraphics[width=\columnwidth]{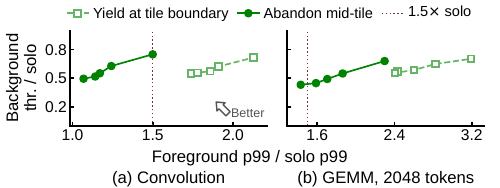}
\vspace{-2em}
\caption{Foreground latency and background throughput under tile-boundary yielding and in-tile abandonment for (a)~convolution and (b)~GEMM. Points correspond to pressed allocations of 2, 8, 16, 33, and 66 SMs.}
\label{fig:yield}
\end{figure}

\phantomsection
\label{sec:eval-yield}
\noindent\textbf{Fine-grained reclamation.}
We compare tile-boundary yielding and in-tile abandonment across pressed allocations of 2--66 SMs (Fig.~\ref{fig:yield}). With convolution, in-tile abandonment reduces foreground p99 from 351 to 221\,$\mu$s at 16 SMs and meets the 1.5$\times$ latency target at allocations of up to 33 SMs. For GEMM, foreground p99 decreases from 489 to 320\,$\mu$s at 16 SMs, with background throughput decreasing from 59\% to 49\% of solo because abandonment interrupts software-pipelined execution. In a separate GEMM experiment, in-tile yielding reduces SM reclamation latency from approximately 180 to 18\,$\mu$s. Finer yield points therefore expand the range of allocations that satisfy foreground latency targets, with configurable yield-point spacing allowing kernels to balance reclamation latency and execution cost.

\begin{table}[t]
\centering
\footnotesize
\setlength{\tabcolsep}{3pt}
\caption{Completion time (ms) and continuation launch counts (in parentheses) under periodic foreground demand. Each baseline is paired with a continuation run in the same session.}
\vspace{-1em}
\label{tab:readmit}
\begin{tabular}{@{}rrrrr@{}}
\toprule
& \multicolumn{2}{c}{Single-launch session} & \multicolumn{2}{c}{Fixed-launch session} \\
\cmidrule(lr){2-3}\cmidrule(l){4-5}
Demand & Single & Cont. & Fixed (22) & Cont. \\
\midrule
0\% & 2.10 & 3.09 (5) & 3.17 & 3.09 (5) \\
25\% & 27.2 & 4.35 (7) & 4.43 & 4.39 (7) \\
50\% & 32.8 & 5.71 (9) & 5.72 & 5.68 (9) \\
75\% & 32.9 & 8.93 (13) & 9.67 & 9.76 (15) \\
90\% & -- & -- & 14.98 & 15.00 (23) \\
\bottomrule
\end{tabular}
\end{table}
\noindent\textbf{Elastic work readmission.}
We compare device-controlled continuations with single-launch and fixed multi-launch execution of a compute-bound kernel in a CUDA graph (Table~\ref{tab:readmit}). Under 25--75\% foreground demand, single-launch execution takes 3.7--6.3$\times$ longer because exited programs cannot regain released SMs. A fixed plan of 22 launches achieves comparable completion times, while device-controlled continuations require only 7--15 launches. At 90\% demand, the controller adapts to 23 launches. Without competing demand, continuations add approximately 1\,ms. Device-controlled continuations thus recover released capacity and adapt the number of launches to runtime demand without requiring a predetermined launch sequence.

\noindent\textbf{Transport validation.}
To validate the transport under frequent allocation changes, we repeatedly contract and expand a 32-SM window at intervals of 25--750\,$\mu$s with up to seven background kernels under eager execution and CUDA graph replay. Across 1.87 million calls and 144 million abandoned and resumed tiles, outputs match solo execution, with no lost or duplicated work detected. The observed violations of a 50\,$\mu$s reaction bound account for at most 0.2\% of transitions for streaming, convolution, and probe kernels, and up to 2.7\% for GEMM and mixed-kernel workloads. Tightening the bound to 20\,$\mu$s increases these rates to at most 0.6\% and 1--11\%, respectively. These violations arise when contention extends tile execution beyond its estimated duration, and the runtime miss counter undercounts them.
\subsection{Overhead and Applicability}
\label{sec:eval-overhead}
\begin{figure}[t]
\centering
\includegraphics[width=\columnwidth]{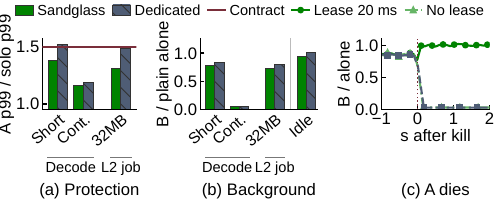}
\vspace{-1.5em}
\caption{Common transport versus a dedicated implementation of the same policy. (a)Foreground latency. (b)Background throughput. (c)Recovery after foreground termination.}
\label{fig:reusecost}
\end{figure}

\phantomsection
\label{sec:eval-dedicated}
\noindent\textbf{Cost of the common transport.}
We compare \sys{} with an 82-line dedicated kernel implementing the same gated policy (Fig.~\ref{fig:reusecost}). \sys{} reduces foreground p99 by 3--12\%, at a background throughput cost of approximately six percentage points under contention and 4--7\% while idle. Increasing the streaming workload from 64 to 256~Mi elements amortizes idle overhead from 3.8\% to 1.3\%. A 20\,ms lease also restores background throughput after foreground termination, compared with approximately 3\% without leases.

\begin{figure}[t]
\centering
\includegraphics[width=\columnwidth]{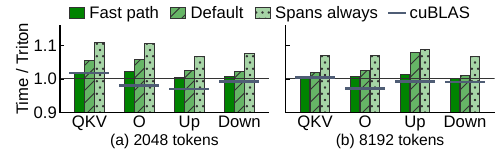}
\vspace{-2em}
\caption{Resource-window enforcement overhead on Qwen3-8B prefill GEMMs relative to uncontrolled Triton GEMMs. Horizontal lines indicate cuBLAS execution time.}
\vspace{-.5em}
\label{fig:gemmcost}
\end{figure}

\noindent\textbf{Control overhead.}
We further examine how enforcement granularity affects kernel execution costs using Qwen3-8B prefill GEMMs (Fig.~\ref{fig:gemmcost}). The solo fast path adds 0.3--2.2\% overhead, tile-boundary checks add 1.2--8.0\%, and in-tile control adds 6.6--10.8\%, largely due to refilling Triton's software pipeline. Publishing demand adds approximately 2\% to decode-step latency. These differences motivate configuring control granularity separately for each kernel.

\begin{figure}[t]
\centering
\includegraphics[width=\columnwidth]{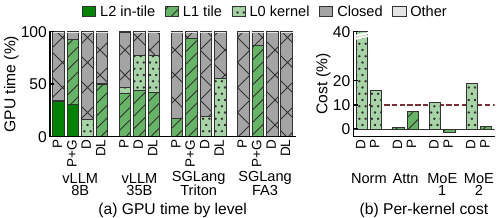}
\vspace{-2em}
\caption{Kernel coverage under a 10\% overhead budget. (a)~GPU time by control level. (b)~Per-kernel control overhead. P, D, and DL denote prefill, decode, and long-context decode; P+G uses cooperative GEMMs for prefill.}
\label{fig:transparency}
\end{figure}

\phantomsection
\label{sec:eval-transparent}
\noindent\textbf{Kernel coverage.}
Given these execution costs, we measure the fraction of GPU time that supports fine-grained control within a 10\% per-kernel overhead budget (Fig.~\ref{fig:transparency}). Automatic rewriting covers 34--50\% of GPU time in vLLM prefill and long-context decode workloads, while SGLang with FlashAttention-3 relies predominantly on closed kernels. Replacing only the linear layers with cooperative GEMMs extends fine-grained control to 86--93\% of prefill GPU time across the tested backends, with at most a 3\% change in total GPU execution time. 

\noindent\textbf{Hardware portability.}
We evaluate portability through matched-policy experiments on NVIDIA B200 and AMD MI350X GPUs. On B200, the same transport and policy modules reduce foreground p99 by 18--40\% under pausing while increasing background throughput relative to host gating. On MI350X, compared with native PyTorch execution, the HIP prototype reduces foreground p99 by 3--10\% under pausing and demand-dependent shrinking, maintains comparable GEMM throughput, and improves streaming throughput by 17--39\%, with the largest gain obtained using pacing.

\FloatBarrier
\vspace{-.5em}
\section{Discussion}
\label{sec:discussion}

\noindent\textbf{Policy portability and enforcement capabilities.}
The resource window decouples sharing policies from kernel implementations and GPU architectures, whose capabilities determine control granularity and reaction latency. Resource windows do not manage HBM capacity or device-level hardware isolation (e.g., MIG), cannot reserve SM capacity against non-cooperative kernels, and provide only best-effort reaction bounds under contention. Hardware notifications to resident programs and hardware-enforced SM placement could improve enforcement without changing the policy interface.

\noindent\textbf{When does dynamic sharing pay off?}
Dynamic enforcement benefits workloads whose demands or performance targets change during execution. Under sustained contention, static allocations may perform better when non-cooperative kernels limit access to available SMs. Fine-grained control adds kernel-dependent overhead, especially when window checks disrupt software pipelining~\cite{twill}. These trade-offs motivate adapting enforcement granularity to kernel capabilities and policy requirements.

\section{Related Work}
\label{sec:related}

\noindent\textbf{Partitioning and launch scheduling.}
MIG, MPS, and Green Contexts partition or limit GPU resources, while related systems optimize partition sizes and workload placement or multiplex models and execution stages~\cite{mig,mps,greenctx,gslice,miso,gpulet,igniter,usher,mudi,boer,muxserve,bullet,llmstation,nanoflow}. Software schedulers coordinate kernel admission, dispatch, and preemption~\cite{orion,mosaic,reef,nixie,paella}. Bless and PD-Multiplexing redistribute work across pre-created partitions, while TPC masks and dispatch-packet mechanisms control SM placement at launch~\cite{bless,pdmux,pdmuxpaper,libsmctrl,nvtaskset,krisp,sgdrc}. LithOS combines quotas, lending, and DVFS for sliced kernels~\cite{lithos}. These systems allocate resources mainly via partitioning, dispatch, or launch-time placement. \sys{} provides a common transport for allocation changes during execution, with launch-boundary control for closed kernels.

\noindent\textbf{Interference-aware GPU sharing.}
Existing systems mitigate interference by regulating kernel launches~\cite{tgs,strait,dilu}, metering GPU time~\cite{disengaged,timegraph,gemini}, throttling execution under hardware contention~\cite{dyncta,kayiran14}, or controlling shared interconnect traffic~\cite{c2cserve}. Other work allocates execution resources within SMs~\cite{smk,gpuqos}. \sys{} provides a common interface for per-kernel resource allocation policies and complements mechanisms targeting other interference dimensions, such as shared interconnect traffic.

\noindent\textbf{Elastic kernels.}
EffiSha, FLEP, Tally, and XSched support cooperative yielding or preemption, while Chimera and GPREEMPT use hardware- or driver-level mechanisms~\cite{effisha,flep,tally,xsched,chimera,gpreempt}. Elastic kernels regulate resource usage across programs, and Blackwell's cluster launch control redistributes pending work~\cite{elastickernels,clc,cudaguide}. MorphX supports host-controlled SM resizing with relaunch-based recovery, while ExpertPlex reallocates SMs through device-side signaling~\cite{morphx,expertplex}. \sys{} unifies resource reclamation and work readmission through a policy-independent transport shared across compatible kernels.

\noindent\textbf{Programmable scheduling.}
ghOSt, Syrup, and sched\_ext expose programmable CPU scheduling interfaces~\cite{ghost,syrup,schedext}. On GPUs, XSched supports programmable command-queue scheduling and context-level preemption during CUDA graph replay~\cite{xsched,xschedrepo}, while gpu\_ext exposes verified hooks for GPU driver operations and in-kernel work balancing~\cite{gpuext}. \sys{} complements these interfaces with a kernel-level resource-allocation and recovery contract, enabling policy reuse across kernel implementations and runtime adaptation of GPU allocations.

\section{Conclusion}
We presented \sys{}, a common transport for programmable GPU sharing. Its \emph{resource window} serves as a narrow waist between sharing policies and kernel execution, enabling cross-kernel policy reuse and runtime policy adaptation. Our evaluation shows efficient resource enforcement and low policy implementation effort across diverse sharing scenarios.

\bibliographystyle{plain}
\bibliography{refs}

\end{document}